\documentclass[conference]{IEEEtran}
\IEEEoverridecommandlockouts
\usepackage{cite}
\usepackage{amsmath,amssymb,amsfonts}
\usepackage{graphicx}
\usepackage{textcomp}
\usepackage{xcolor}
\usepackage{booktabs}
\usepackage{array}
\usepackage{url}
\usepackage{adjustbox}
\usepackage[hidelinks]{hyperref}
\graphicspath{{figs/}}
\newcommand{\cond}[1]{\textsf{#1}}
\newcommand{\tr}[2]{\cond{#1}$\rightarrow$\cond{#2}}

\begin{document}

\title{Do Fillers Reveal Generator Fingerprints?\\Shared Traces, Condition Shift and Transfer in Speech Deepfake
Attribution}

\author{\IEEEauthorblockN{\textbf{Tarini Sai Padmanabhuni}\qquad \textbf{Sanjith Kumar}\qquad \textbf{Ayush Sahu}}
\IEEEauthorblockA{DetectifAi\\
\texttt{\{tarini, sanjith.kumar, ayush.sahu\}@detectif.ai}}}

\maketitle

\begin{abstract}
Short, low-semantic vocalisations such as \emph{uh}, \emph{um} and \emph{mm-hmm} carry almost no lexical content,
which suggests that they might expose a speech generator's fingerprint more cleanly than words. We test this in
three generator families (vocoder copy-synthesis, open zero-shot text-to-speech and a commercial service with
cloned voices), with every synthetic clip paired to a real recording of the same speaker and words, and with
speakers, voices and source recordings disjoint between training and test. Within their own condition, fillers are about
as informative as duration-matched content words, and for commercial speech more so. As training material for
full sentences, however, they are worse: with filler- and word-trained attributors matched on training speakers and
clips, and with confidence intervals that include training variance, the deficit exceeds five points for every
main feature in the two text-to-speech families. We show why a fingerprint that is demonstrably shared by fillers and
sentences still transfers poorly. Part of the deficit is a condition-wide shift in feature space, which a
deployable normalisation against genuine recordings of each material type removes: for vocoders, fillers then
train about as well as words for four of the five main features. The rest reflects how the generator renders fillers: in the text-to-speech families only
26--49\% of the fillers' generator signal lies in the subspace that separates generators on sentences, against
76--88\% for short crops cut from sentences (both at the SSL models' CNN output). Isolated vocoded clips also carry onset and offset artefacts, which we separate from clip
length. We report which detection-side claims hold up only weakly, and give recommendations for evaluating
short-clip attribution.
\end{abstract}


\section{Introduction}
Source tracing asks \emph{which} system produced a synthetic utterance. It complements binary deepfake detection and
supports forensic analysis and accountability~\cite{klein2024sourcetracing,klein2025openset,firc2025stopa}.
Attributors exploit passive fingerprints, unintended traces that generators leave in the waveform or
spectrum~\cite{pizarro2024residual,zhang2023vocoderfp,sun2023vocoder}. Recent work reports that imperceptible
fingerprints are generally more persistent than perceptible ones and tests their consistency across speaker and text
variations, noting that content-independence had not been verified before~\cite{li2026perceptible}.

If a fingerprint persists across content, it should be readable from any material. Fillers and backchannels
(\emph{uh}, \emph{um}, \emph{mm-hmm}) are ubiquitous in conversation, short and nearly free of lexical content, so
they are a natural candidate for a compact, content-agnostic probe. Existing studies vary speakers or
prompts~\cite{li2026perceptible,pirlogeanu2026}, analyse phoneme-level divergence~\cite{phonemedf2026}, or study
silence and boundary shortcuts~\cite{muller2021silver,zhang2023silence,zhang2021partialspoof}. None holds generator
and voice fixed, varies only what is said, and measures both how informative the material is and how well what is
learned from it transfers to ordinary speech.

We do this with matched real and synthetic clips of single fillers, duration-matched content words, full sentences,
short crops cut from inside sentences, and edge-trimmed variants. Our findings:
\begin{itemize}
\item \textbf{Fillers are informative but transfer poorly.} In-condition, they match content words (vocoders, open
TTS) or exceed them (commercial TTS). As training material for sentences they are worse than words, and worse
still than sentence crops of the same length. This survives matching the training sets on speakers and clips, and
confidence intervals that include training variance.
\item \textbf{The fingerprint is shared, yet transfer fails; we explain why.} A content-independent generator trace
exists in fillers and sentences alike. Transfer fails for two reasons: a condition-wide shift, which a deployable
normalisation against genuine recordings largely removes for vocoders and only partly reduces, in most cells, for text-to-speech; and
filler-specific rendering, which accounts for much of the fillers' generator signal in the text-to-speech families.
\item \textbf{Isolated synthesis leaves edge artefacts.} At controlled length, trimming the onset and offset of
isolated vocoded clips costs 6--13 points (WavLM-L and LFCC). We find no such effect beyond length for TTS.
\end{itemize}
We also report which claims hold only weakly: detection-side transfer deficits are smaller and less certain than
attribution deficits once training variance is accounted for, and a few cells built on very small training sets
are not stable (Sec.~\ref{sec:limits}).

\section{Related Work}
\textbf{Fingerprints and source tracing.} Vocoder artefacts support synthetic-voice detection and vocoder
identification~\cite{sun2023vocoder}, and vocoder fingerprints can dominate those of the acoustic
model~\cite{zhang2023vocoderfp}. Residual fingerprints~\cite{pizarro2024residual}, frozen countermeasure
embeddings~\cite{klein2024sourcetracing} and training-free kNN attribution on
self-supervised (SSL) embeddings~\cite{stan2025tada} are common attributors. SSL embeddings also carry linguistic
content: when prompts are shared across generators, attribution of model \emph{checkpoints} drops substantially, while attribution of
architectures is only slightly affected~\cite{pirlogeanu2026}. Li et~al.~\cite{li2026perceptible} distinguish
perceptible from imperceptible fingerprints and find the latter more persistent.

\textbf{Shortcuts.} Countermeasures exploit leading or trailing
silence~\cite{muller2021silver,chettri2020silence,zhang2023silence,shim2024silence}. Boundary and splice artefacts
are central to partial-spoof detection~\cite{zhang2021partialspoof,cai2022boundary,negroni2024splice}, and short
utterances degrade detectors~\cite{liu2023aasist2,rawtfnet2025,lensdf2025,fakemamba2025,shi2026hi}. Isolated fillers
are short and bounded by synthesis edges on both sides, so these shortcuts are central here.

\section{Data and Protocol}
\label{sec:data}
\textbf{Conditions.} All real material comes from AMI meeting speech (individual headset microphones,
16\,kHz)~\cite{carletta2005ami}. Every condition is built identically for the real clip and each synthetic version:
\cond{A}, a single filler or backchannel (median 0.6--0.8\,s); \cond{B}, one or two content words matched to
\cond{A} on duration; \cond{C}, a sentence of at least eight words (median 4.3--5.1\,s); \cond{D}, an interior crop
of a sentence with a duration drawn from \cond{A}, which is short but has no synthesis onset or offset; and
\cond{At}/\cond{Bt}, \cond{A}/\cond{B} with 80\,ms trimmed from both ends. Two \emph{filler-string} conditions test
whether length helps fillers (Appendix~\ref{app:long}): \cond{E} concatenates one speaker's separately synthesised
fillers to a target length of 3--6\,s with 10\,ms fades (on average 6.5--9.3 segments depending on the arm, so 13--19 synthesis edges), and \cond{Et} does the same
with every segment trimmed by 80\,ms before concatenation.

\textbf{Three generator families.}
\emph{Arm 1, vocoders:} each real segment is re-synthesised by HiFi-GAN~\cite{kong2020hifigan}, the v2 checkpoint of BigVGAN~\cite{lee2023bigvgan},
Vocos~\cite{siuzdak2024vocos}, EnCodec (6\,kbps)~\cite{defossez2023encodec} and DAC~\cite{kumar2023dac}, so each fake
has an exact real twin.
\emph{Arm 2, open zero-shot TTS:} XTTS-v2~\cite{casanova2024xtts}, F5-TTS~\cite{chen2025f5tts},
Chatterbox~\cite{chatterbox2025}, CosyVoice~2~\cite{du2024cosyvoice2} and Spark-TTS~\cite{wang2025sparktts} clone each
AMI speaker from a separate 5--8\,s prompt and speak the same text as the real clip.
\emph{Arm 3, commercial TTS:} four ElevenLabs models~\cite{elevenlabs} render the same texts in instant voice clones
of the same AMI speakers, each created from about two minutes of that speaker's speech not used in any evaluation
set. Here the generator decides how a filler is realised, not only how it is vocoded. Every TTS render passes a
Whisper-based quality gate~\cite{radford2023whisper}, and only items that pass for the real clip and all systems are
kept. The commercial models pass 96--99\% of renders on the first attempt, so the gate removes few of their fillers. A
fourth set, the same commercial models with stock voices and an unmatched real class, is reported in
Appendix~\ref{app:stock}.

\textbf{Strict split.} Five cross-validation folds are grouped by speaker. No speaker, voice or source recording occurs on both sides of any train$\rightarrow$test cell, and
no transcript does either, except that filler-to-filler cells (\cond{A}, \cond{At}) necessarily share the handful of
filler words; this may favour fillers slightly in the in-condition contrast H1, but not in the transfer contrasts. Probe hyperparameters are selected on an inner
fold of the \emph{training} condition only. Filler strings and single fillers must not share speakers, so fillers
come from half of each fold's speakers. As a result, the original filler training sets contain fewer speakers than the
word and crop training sets: half as many as the word sets in Arm 1 and about two thirds as many in Arms 2--3, and
about half as many as the crop sets (40--50\%) in every arm (Table~\ref{tab:sizes}). We therefore report every transfer contrast
with training sets \emph{matched}: in each fold and repetition, a random 80\% of the filler side's training speakers
is drawn, the same number of speakers is drawn on the comparison side, and both sides are cut to the same number of
clips with a speaker-stratified draw (20 repetitions).

\begin{table}[t]
\centering
\caption{Training-set size per fold (speakers / clips), averaged over folds. Left: the strict split. Right: the
matched sets for the filler-vs-word (\cond{A}\,=\,\cond{B}) and filler-vs-crop (\cond{A}\,=\,\cond{D}) contrasts (the filler-string contrasts of
Appendix~\ref{app:long} use their own matched sets).}
\label{tab:sizes}
\footnotesize
\begin{tabular}{@{}lccccc@{}}
\toprule
 & \multicolumn{3}{c}{Strict split (per fold)} & \multicolumn{2}{c}{Matched} \\
\cmidrule(lr){2-4}\cmidrule(lr){5-6}
Arm & \cond{A} & \cond{B} & \cond{D} & \cond{A} = \cond{B} & \cond{A} = \cond{D} \\
\midrule
Arm 1 & 46 / 390 & 92 / 390 & 93 / 930 & 37 / 159 & 37 / 311 \\
Arm 2 & 30 / 90 & 46 / 90 & 74 / 239 & 24 / 49 & 24 / 69 \\
Arm 3 & 40 / 183 & 60 / 183 & 81 / 419 & 32 / 97 & 32 / 141 \\
\bottomrule
\end{tabular}

\end{table}

\section{Features, Probes and Statistics}
\label{sec:methods}
\textbf{Frozen features.} LFCC statistics~\cite{sahidullah2015lfcc}; TRILLsson~\cite{shor2022trillsson};
WavLM-Large~\cite{chen2022wavlm} and XLS-R~\cite{babu2022xlsr}, mean-pooled per layer; and the SSL encoder of an
anti-deepfake model, AntiDeepfake-MMS-300M (ADF-MMS)~\cite{ge2025antideepfake,pratap2023mms}. Appendix~\ref{app:more} lists
further features (a residual spectrum, AASIST~\cite{jung2022aasist}, other AntiDeepfake encoders), which agree (AASIST is uninformative).

\textbf{Tasks and probe.} \emph{Detection} separates real from fake (EER); \emph{attribution} is $K$-way
classification among the fakes ($K=5,5,4$; accuracy). The main probe is a class-weighted ridge classifier on
standardised features. For SSL features the layer and penalty are chosen on an inner fold (the layer once per fold on the full training set, reused by the matched draws). A non-linear probe, an MLP with one or two
hidden layers of 512 units (3-seed ensemble), is evaluated on the same matched training sets
(Sec.~\ref{sec:h2}, Appendix~\ref{app:mlp}).

\textbf{Uncertainty.} Out-of-fold scores are pooled, and uncertainty comes from a speaker-cluster bootstrap (1000
draws)~\cite{efron1993bootstrap} with shared draws, so contrasts between cells are paired. A test-only bootstrap
ignores the variance due to \emph{which} speakers and clips trained each probe. Our matched CIs therefore pool the
training repetitions with the test bootstrap: 20 for the ridge contrasts, 10 for the MLP and for the comparison of
feature treatments (Table~\ref{tab:ix}), 5 for the edge control. Cells labelled ``unmatched'', and the stock-voice set
(Appendix~\ref{app:stock}), use test-only CIs. The matched CIs are about twice as wide as test-only ones (median width for
attribution: 9, 17 and 14 points in Arms 1--3, against 4, 9 and 8).

\textbf{Equivalence.} Our hypotheses are ``at least as good as'' claims, so we classify every contrast $\Delta$
(sign-adjusted so that $\Delta>0$ favours the filler side) with its 90\% CI $[l,u]$ against a margin
$\delta$~\cite{schuirmann1987tost}, applying the first rule that holds: \emph{worse beyond the margin} ($u<-\delta$),
\emph{equivalent} ($-\delta<l$, $u<\delta$), \emph{better} ($l>0$), \emph{non-inferior} ($l>-\delta$), \emph{worse, margin not excluded}
($u<0$: significantly worse, but not shown to be worse by more than $\delta$) or \emph{inconclusive}. Verdicts use the
90\% CI; tables print the 95\% CI, so a printed interval can reach slightly beyond the one used for the verdict We use $\delta=5$ points for both accuracy and EER. This margin is a convention, not
a derived quantity; Sec.~\ref{sec:limits} discusses its limits.

\section{Results}
\subsection{Within their own condition, fillers are informative}
\label{sec:h1}
Trained and tested on the same condition, the three SSL features (WavLM-L, XLS-R, ADF-MMS) attribute fillers at 91--96\% in Arms 1--2
and 94--96\% in Arm 3, and sentences at 99--99.9\%. With matched training sets, filler and word attribution are
equivalent, non-inferior or better for every main feature in Arm 1 and all but one in Arm 2 (inconclusive). TRILLsson favours
fillers by 10--13 points in both arms. In Arm 3, fillers are better than words for every main feature (+4 to +14 points).

Part of this commercial-TTS advantage is not a passive fingerprint. Clip duration alone attributes Arm-3 fillers at
about 40\% (chance 25\%): the models differ in how long they make a filler, and the largest gains come from spectral and
paralinguistic features (TRILLsson +14, LFCC +10). The models \emph{render} fillers in characteristically different ways, which is
model-specific information but not an imperceptible trace.

For detection, filler- and word-trained detectors are equivalent within $\pm5$ points for nearly every main feature in
Arms 1 and 3, and mostly inconclusive in Arm 2. In Arm 3 this equivalence says little, because with SSL features both reach
at most about 3\% EER in-condition on these short clips and so cannot differ by much.

\subsection{As training material for sentences, fillers are worse}
\label{sec:h2}
\begin{figure*}[t]
\centering
\includegraphics[width=\textwidth]{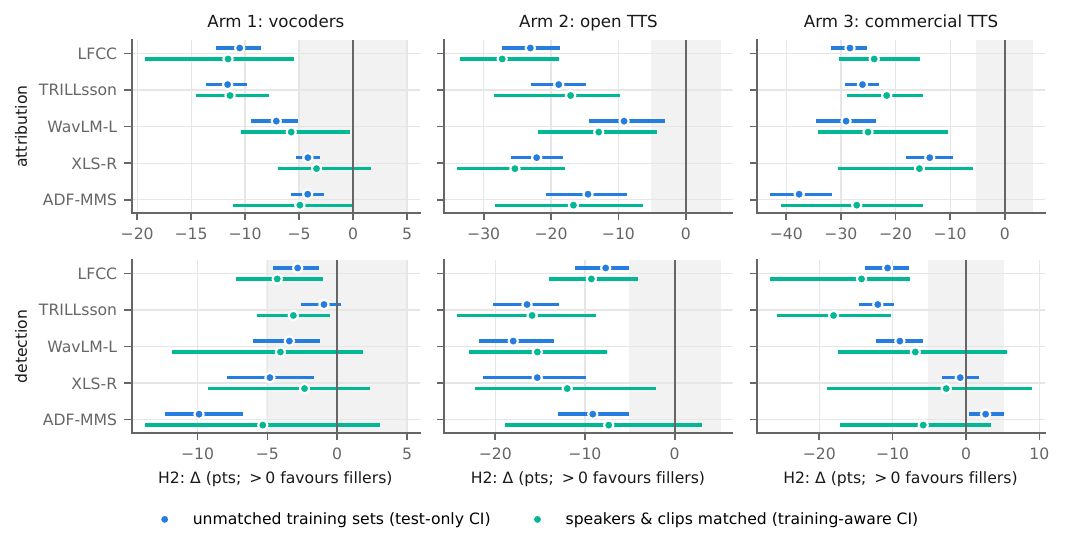}
\caption{H2 per feature and arm: unmatched training sets with test-only 95\% CIs (blue) and speaker- and clip-matched training
sets with training-aware 95\% CIs (green). Shaded: $\pm5$-point margin.}
\label{fig:h2}
\end{figure*}

Table~\ref{tab:h2} and Fig.~\ref{fig:h2} contrast attributors trained on fillers (\tr{A}{C}) with attributors
trained on content words (\tr{B}{C}), both tested on the same sentences (contrast H2). ``Unmatched'' uses the strict-split training sets with test-only
CIs; ``matched'' uses training sets with equal speakers and clips and CIs that include training variance.

\textbf{Attribution.} Fillers are worse training material in every arm. In Arms 2 and 3 the deficit lies beyond
the $\pm5$-point margin for every main feature (matched: $-13$ to $-27$ and $-16$ to $-27$ points); Arm 2 WavLM-L only
just (90\% upper bound $-5.5$). In Arm 1 it is
smaller ($-3$ to $-12$): beyond the margin for LFCC and TRILLsson, significantly worse without the margin being
excluded for WavLM-L and ADF-MMS, and inconclusive for XLS-R. Matching changes the magnitudes by up to 11 points and moves some verdicts within the `worse' range (Arm 1 XLS-R becomes
inconclusive), but no direction and no arm-level conclusion. The largest change is
ADF-MMS in Arm 3, from $-37.6$ to $-27.1$.

\textbf{Sentence crops beat both.} Training on interior crops of sentences, which have the length of a filler but
no synthesis edges and no filler-specific rendering, transfers better still. The matched filler-vs-crop deficit
(contrast H2b: \tr{A}{C} vs.\ \tr{D}{C}) is larger than the filler-vs-word deficit in most cells, up to $-40$ points in Arm 3. The material that
transfers best is therefore not ``content-free'' material. It is material \emph{rendered in the same context as the
target}. Content words mostly lie between fillers and crops because, like fillers, they were synthesised in isolation. Making
filler material longer does not help: concatenated filler strings of sentence length are worse training material
for sentences than sentences themselves by 6--59 points, beyond the margin in 27 of 30 matched attribution cells
(Appendix~\ref{app:long}).

\textbf{A non-linear probe agrees.} Trained on the same matched draws, the MLP probe finds fillers worse training
material than words in all 12 attribution cells (LFCC, TRILLsson, WavLM-L and XLS-R in three arms), beyond the margin
in 10, by 7--37 points. Its deficits are mostly larger than the ridge probe's: extra capacity fits filler-specific
cues that sentences lack. Against sentence crops (H2b), fillers are worse beyond the margin in all 12 cells. Within
their own condition, the MLP never finds fillers worse than words (Appendix~\ref{app:mlp}).

\textbf{The recipe of Li et~al.} We also applied the attribution recipe of Li et~al.~\cite{li2026perceptible} (their WavLM-AASIST and
w2v-bert-MLP attributors). The configurations in their released code (WavLM-Base+ and w2v-BERT~2.0~\cite{barrault2023seamless}
front ends, last-layer read-out, inputs tiled to 4\,s) attribute our short clips poorly; the WavLM-Base+ head reaches
only 20--44\% in-condition in Arm 1 (chance 20\%), and no better untiled (20--39\%). They therefore offer no evidence either way. Their MLP head on our
inner-fold-selected layers is well-behaved and shows the same direction as our probes (Arm 3: filler training worse by 4--31 points for every
learned variant).

\begin{table*}[t]
\centering
\caption{H2: attribution and detection on sentences after training on fillers minus after training on content
words (points, sign-adjusted; $<0$: fillers worse). Unmatched: strict-split training sets, test-only CI. Matched: equal
training speakers and clips, mean of 20 repetitions, 95\% CI including training variance. $\pm5$: verdict at the
5-point margin from the 90\% CI (W$_{>}$ worse beyond the margin, W$_{<}$ worse with the margin not excluded,
? inconclusive, NI non-inferior, E equivalent, B better); all later tables use these verdicts.}
\label{tab:h2}
\footnotesize
\begin{tabular}{@{}llrlcrlc@{}}
\toprule
 & & \multicolumn{3}{c}{Attribution (accuracy, pts)} & \multicolumn{3}{c}{Detection (EER, pts)} \\
\cmidrule(lr){3-5}\cmidrule(lr){6-8}
Arm & Feature & Unmatched & Matched [95\% CI] & $\pm$5 & Unmatched & Matched [95\% CI] & $\pm$5 \\
\midrule
Arm 1 & LFCC & $-$10.5 & $-$11.6 \scriptsize[$-$19, $-$5] & W$_{>}$ & $-$2.8 & $-$4.3 \scriptsize[$-$7, $-$1] & W$_{<}$ \\
 & TRILLsson & $-$11.6 & $-$11.4 \scriptsize[$-$15, $-$8] & W$_{>}$ & $-$0.9 & $-$3.1 \scriptsize[$-$6, $-$1] & W$_{<}$ \\
 & WavLM-L & $-$7.1 & $-$5.7 \scriptsize[$-$10, 0] & W$_{<}$ & $-$3.4 & $-$4.1 \scriptsize[$-$12, 2] & ? \\
 & XLS-R & $-$4.2 & $-$3.4 \scriptsize[$-$7, 2] & ? & $-$4.8 & $-$2.3 \scriptsize[$-$9, 2] & ? \\
 & ADF-MMS & $-$4.2 & $-$4.9 \scriptsize[$-$11, 0] & W$_{<}$ & $-$9.9 & $-$5.3 \scriptsize[$-$14, 3] & ? \\
\addlinespace
Arm 2 & LFCC & $-$23.1 & $-$27.3 \scriptsize[$-$34, $-$19] & W$_{>}$ & $-$7.7 & $-$9.3 \scriptsize[$-$14, $-$4] & W$_{<}$ \\
 & TRILLsson & $-$18.9 & $-$17.1 \scriptsize[$-$28, $-$10] & W$_{>}$ & $-$16.5 & $-$15.9 \scriptsize[$-$24, $-$9] & W$_{>}$ \\
 & WavLM-L & $-$9.2 & $-$12.9 \scriptsize[$-$22, $-$4] & W$_{>}$ & $-$18.0 & $-$15.3 \scriptsize[$-$23, $-$8] & W$_{>}$ \\
 & XLS-R & $-$22.1 & $-$25.4 \scriptsize[$-$34, $-$18] & W$_{>}$ & $-$15.3 & $-$12.0 \scriptsize[$-$22, $-$2] & W$_{<}$ \\
 & ADF-MMS & $-$14.5 & $-$16.7 \scriptsize[$-$28, $-$6] & W$_{>}$ & $-$9.1 & $-$7.4 \scriptsize[$-$19, 3] & ? \\
\addlinespace
Arm 3 & LFCC & $-$28.3 & $-$23.9 \scriptsize[$-$30, $-$15] & W$_{>}$ & $-$10.7 & $-$14.2 \scriptsize[$-$27, $-$8] & W$_{>}$ \\
 & TRILLsson & $-$26.0 & $-$21.6 \scriptsize[$-$29, $-$15] & W$_{>}$ & $-$12.0 & $-$18.1 \scriptsize[$-$26, $-$10] & W$_{>}$ \\
 & WavLM-L & $-$29.1 & $-$25.0 \scriptsize[$-$34, $-$10] & W$_{>}$ & $-$9.0 & $-$6.9 \scriptsize[$-$17, 6] & ? \\
 & XLS-R & $-$13.7 & $-$15.6 \scriptsize[$-$31, $-$6] & W$_{>}$ & $-$0.8 & $-$2.7 \scriptsize[$-$19, 9] & ? \\
 & ADF-MMS & $-$37.6 & $-$27.1 \scriptsize[$-$41, $-$15] & W$_{>}$ & +2.7 & $-$5.8 \scriptsize[$-$17, 3] & ? \\
\bottomrule
\end{tabular}

\end{table*}

\textbf{Detection.} Detection deficits are smaller and less certain. With matched sets and training-aware CIs, the
filler-vs-word detection deficit lies beyond the margin for only 2 of 5 features in each TTS arm (TRILLsson and
WavLM-L in Arm 2; LFCC and TRILLsson in Arm 3) and is significantly worse without the margin being excluded, or inconclusive,
for the rest. Arm 1 has no
feature beyond the margin. We therefore do not claim a general detection deficit beyond five EER points.

The equal-error rate also hides a practical failure. At the probe's own decision threshold, which uses no test data,
filler-trained detectors misjudge sentences. For WavLM-L, Arm-2 detectors trained on fillers call 57\% of real
sentences fake, and Arm-3 detectors pass 70\% of fake sentences as real. Section~\ref{sec:why} shows that this is
the same condition shift that limits attribution, and that it can be corrected.

\section{Why a Shared Fingerprint Transfers Poorly}
\label{sec:why}
\subsection{A content-independent fingerprint exists}
Two analyses show a generator trace shared by fillers and sentences. The first is the spectral fingerprint
$\Delta$E: the mean mel-band energy of each fake minus that of its real twin, the residual energy of Li
et~al.~\cite{li2026perceptible}, who follow Pizarro et~al.~\cite{pizarro2024residual} (our definition follows their
released code), averaged per generator and condition. Corrected for estimation noise with split-half reliabilities stepped up to full sample size
(Spearman--Brown~\cite{spearman1910,brown1910}), the filler and sentence fingerprints of a generator correlate at
1.00 in Arm 1, 0.83 in Arm 2 and 0.82 in Arm 3 (raw 0.99, 0.70 and 0.78), against 0.29, 0.40 and 0.42 (raw) between different generators. Second,
SSL embeddings: removing each utterance's content and speaker by subtracting the mean over its generator versions
leaves a per-generator offset. Its direction learned on fillers and on sentences agrees (cosine, corrected likewise, best
layer) at 0.92, 0.76 and 0.61 for WavLM-L in Arms 1--3 (raw 0.89, 0.69, 0.57), where unrelated traces would give 0. For WavLM-L the
trace is strongest at the CNN output and fades with depth, and the probes' inner folds select early layers too (median
layer 2--4 of layers 0--24). The shared fingerprint is therefore real, near-identical
for vocoders and partial for TTS. Both analyses need the real twin or all generator versions of an utterance, so
they are diagnostics, not attributors.

\subsection{Condition shift: real-reference normalisation}
When filler-trained probes fail on sentences, they assign most sentences to one or two generators. This is the
signature of a condition-wide shift in feature space. We remove it without test data: every condition is centred
and scaled with the statistics of \emph{genuine} clips of that condition from the training-fold speakers. An analyst
can always collect real recordings of each material type; neither the test clips nor any labels are used. We
compare this with a transductive normalisation that uses the statistics of the unlabelled test set, and with an
oracle described below (Table~\ref{tab:ix}).

\begin{table*}[t]
\centering
\caption{Attribution on sentences (\%) after training on fillers / on content words, full training sets. Plain:
standard probe. Real-ref.: each condition normalised with genuine clips of that condition from training speakers
(deployable). Transductive: test set normalised with its own unlabelled statistics. Sentence subspace$^\dagger$:
oracle diagnostic, features projected onto the generator subspace estimated from labelled training-fold sentences.
Last column: matched H2 (points) and its $\pm5$ verdict (90\% CI) with the plain probe, with real-reference
normalisation and with the oracle projection, from the first 10 of
the 20 repetitions of Table~\ref{tab:h2} (the comparison is paired within them); the plain values therefore
differ slightly from Table~\ref{tab:h2}'s 20-repetition means, and one verdict differs: Arm 2 WavLM-L is W$_{<}$ here
and W$_{>}$ in Table~\ref{tab:h2}.}
\label{tab:ix}
\footnotesize
\begin{tabular}{@{}llccccc@{}}
\toprule
 & & \multicolumn{4}{c}{Accuracy on sentences, \tr{A}{C} / \tr{B}{C} (\%)} & H2, matched \\
\cmidrule(lr){3-6}\cmidrule(lr){7-7}
Arm & Feature & plain & real-ref. & transductive & sentence subspace$^\dagger$ & plain $\to$ real-ref. $\to$ oracle \\
\midrule
Arm 1 & LFCC & 46.4 / 56.9 & 66.5 / 69.8 & 67.0 / 70.3 & 61.6 / 62.4 & $-$10.8 W$_{>}$ $\to$ $-$2.5 E $\to$ $-$0.9 E \\
 & TRILLsson & 38.9 / 50.5 & 44.5 / 48.7 & 45.0 / 51.9 & 41.0 / 44.3 & $-$11.4 W$_{>}$ $\to$ $-$5.9 W$_{<}$ $\to$ $-$2.6 E \\
 & WavLM-L & 91.6 / 98.7 & 96.5 / 96.5 & 98.3 / 99.3 & 86.3 / 90.2 & $-$5.1 W$_{<}$ $\to$ +0.0 E $\to$ $-$4.0 W$_{<}$ \\
 & XLS-R & 92.8 / 97.0 & 95.5 / 97.7 & 97.1 / 99.3 & 90.2 / 93.7 & $-$2.5 ? $\to$ $-$1.3 E $\to$ $-$3.6 W$_{<}$ \\
 & ADF-MMS & 93.2 / 97.4 & 94.0 / 96.4 & 96.1 / 98.7 & 86.8 / 90.8 & $-$4.7 W$_{<}$ $\to$ $-$2.6 E $\to$ $-$4.1 W$_{<}$ \\
\addlinespace
Arm 2 & LFCC & 51.9 / 75.0 & 64.5 / 77.7 & 69.4 / 82.5 & 63.5 / 73.9 & $-$27.2 W$_{>}$ $\to$ $-$18.5 W$_{>}$ $\to$ $-$13.8 W$_{>}$ \\
 & TRILLsson & 41.7 / 60.5 & 45.8 / 62.7 & 45.6 / 66.0 & 45.7 / 52.4 & $-$17.3 W$_{>}$ $\to$ $-$14.5 W$_{>}$ $\to$ $-$5.8 W$_{<}$ \\
 & WavLM-L & 77.7 / 86.8 & 82.1 / 96.3 & 84.9 / 97.1 & 93.4 / 94.6 & $-$11.6 W$_{<}$ $\to$ $-$13.0 W$_{>}$ $\to$ $-$2.0 E \\
 & XLS-R & 73.2 / 95.3 & 84.5 / 96.9 & 86.6 / 98.1 & 89.9 / 90.8 & $-$24.1 W$_{>}$ $\to$ $-$14.1 W$_{>}$ $\to$ $-$0.9 E \\
 & ADF-MMS & 77.7 / 92.2 & 85.6 / 95.1 & 88.2 / 96.5 & 88.0 / 92.6 & $-$17.0 W$_{>}$ $\to$ $-$11.0 W$_{>}$ $\to$ $-$5.5 W$_{<}$ \\
\addlinespace
Arm 3 & LFCC & 44.2 / 72.6 & 45.0 / 72.8 & 56.0 / 76.0 & 49.8 / 57.0 & $-$24.1 W$_{>}$ $\to$ $-$23.5 W$_{>}$ $\to$ $-$8.9 W$_{<}$ \\
 & TRILLsson & 44.3 / 70.3 & 49.2 / 71.6 & 48.3 / 74.1 & 54.1 / 66.0 & $-$20.4 W$_{>}$ $\to$ $-$15.6 W$_{>}$ $\to$ $-$7.9 W$_{>}$ \\
 & WavLM-L & 51.1 / 80.2 & 68.8 / 85.8 & 74.7 / 94.7 & 79.5 / 88.2 & $-$24.0 W$_{>}$ $\to$ $-$16.8 W$_{>}$ $\to$ $-$7.8 W$_{>}$ \\
 & XLS-R & 53.8 / 67.5 & 65.4 / 78.2 & 69.1 / 93.3 & 78.5 / 82.9 & $-$14.0 W$_{>}$ $\to$ $-$11.8 W$_{>}$ $\to$ $-$4.3 W$_{<}$ \\
 & ADF-MMS & 41.3 / 79.0 & 64.5 / 84.7 & 66.1 / 92.0 & 64.5 / 75.5 & $-$24.2 W$_{>}$ $\to$ $-$19.7 W$_{>}$ $\to$ $-$9.4 W$_{>}$ \\
\bottomrule
\end{tabular}

\end{table*}

\textbf{Vocoders: the deficit is almost entirely shift.} With real-reference normalisation, fillers train sentence
attributors as well as words: WavLM-L 96.5\% in both cases. The three SSL features and LFCC become equivalent within
$\pm5$ points (matched H2: $0.0$, $-1.3$, $-2.6$ and $-2.5$, from $-5.1$, $-2.5$, $-4.7$ and $-10.8$). TRILLsson keeps a
smaller deficit ($-11.4$ to $-5.9$).

\textbf{Commercial TTS: shift is part of it.} Normalisation lifts filler-trained attribution from 51.1 to
68.8\% (WavLM-L) and from 41.3 to 64.5\% (ADF-MMS). On the full training sets this nearly halves the gap to words
(WavLM-L $-29.1$ to $-17.0$; ADF-MMS $-37.7$ to $-20.2$). With matched sets the reduction is smaller (WavLM-L $-24.0$
to $-16.8$; ADF-MMS $-24.2$ to $-19.7$), and a deficit beyond the margin remains for every feature. For LFCC
normalisation barely helps ($-24.1$ to $-23.5$).

\textbf{Open TTS: shift is part of it, but not consistently.} Normalisation narrows the matched gap by a similar amount
as in commercial TTS on average (XLS-R $-24.1$ to $-14.1$; ADF-MMS $-17.0$ to $-11.0$), but for WavLM-L it widens it
($-11.6$ to $-13.0$), and every gap stays beyond the margin.

Using the unlabelled test set's own statistics instead (transductive) usually raises accuracy further but, for most
features, narrows the gap no more than genuine recordings do.

\textbf{Detection.} The same normalisation repairs the threshold failure of Sec.~\ref{sec:h2}. Balanced error at
the probe's own threshold for filler-trained WavLM-L detectors falls from 30.9 to 16.2\% in Arm 2 and from 34.8 to
6.3\% in Arm 3. In Arm 2 the residual error moves from false alarms to misses: 57\% of real sentences were called
fake before and 2\% after, while 5\% of fake sentences were passed before and 31\% after.

\subsection{Filler-specific rendering}
\begin{figure*}[t]
\centering
\includegraphics[width=\textwidth]{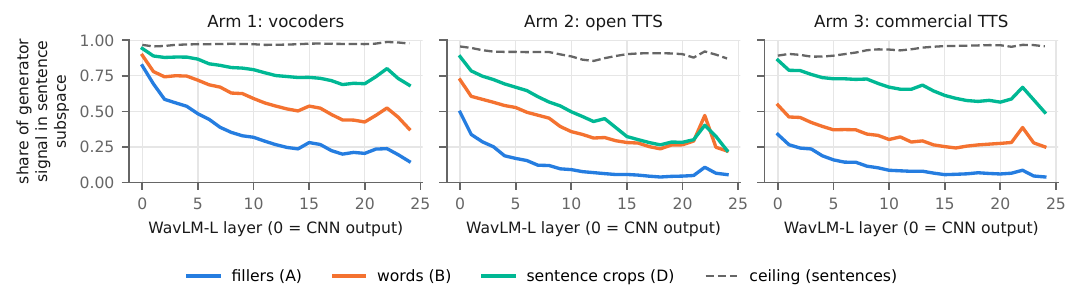}
\caption{Share of each condition's between-generator offset energy that lies in the sentence generator subspace,
per WavLM-L layer (folds crossed; dashed: sentences against sentences, the noise ceiling).}
\label{fig:geom}
\end{figure*}

What remains after the shift is the content of the fillers' generator signal. For each condition we compute the
per-generator offsets described above and measure the share of their energy that lies in the subspace spanned by
the \emph{sentence} offsets. The condition's offsets and the sentence subspace are estimated on disjoint halves of
the folds (and vice versa), so that shared estimation noise cannot inflate the share.
Fig.~\ref{fig:geom} shows WavLM-L. At the CNN output this share is 74--82\% for fillers in Arm 1, but 39--49\% in Arm 2
and 26--34\% in Arm 3 (SSL features), against 59--72\% and 39--54\% for content words, 83--88\% and 76--86\% for
sentence crops, and a ceiling of 89--97\% for sentences themselves (all three features in
Appendix~\ref{app:geom}). For WavLM-L the share falls with depth. The fillers'
generator signal is not much weaker: its between- to within-generator ratio is close to that of words and crops. It points
mostly elsewhere.

An oracle tests the mechanism. Projecting features onto the sentence generator subspace (the $K-1$ directions
estimated from labelled training-fold sentences) before training keeps only the part of the fillers' signal that
sentences also use (matched values in the last column of Table~\ref{tab:ix}). In Arm 2, where about half of that
signal is filler-specific, the projection narrows every gap: WavLM-L and XLS-R become equivalent to word training
(matched H2 $-2.0$ [$-4.0$, $-0.1$] and $-0.9$ [$-3.9$, $2.1$]), ADF-MMS and TRILLsson are left at about $-6$ points
(margin not excluded), and LFCC at $-13.8$ (from $-27.2$). In Arm 3 the matched gaps narrow but remain at 4--9 points,
so there the shared component itself is also weaker. In Arm 1, where the shift already explains the deficit, the
projection adds little: it helps the hand-crafted features (TRILLsson $-5.9$ to $-2.6$, now equivalent), but the SSL
features end slightly worse than with normalisation alone (about $-4$, margin not excluded). Reducing 1024 dimensions to $K-1=4$ discards information
that is useful even on sentences: sentence-trained attributors lose accuracy under the projection as well (Arm 1
WavLM-L 99.9 to 95.7\%), and in Arm 1, where little of the fillers' signal is filler-specific, this loss outweighs
the gain. The oracle is a diagnostic, not a method: it uses labelled sentences.

\textbf{Summary.} Fillers contain the generator fingerprint. For vocoders that is nearly all their generator signal,
and a condition shift hides it (normalisation removes the deficit for four of five main features). For open TTS about half of their generator signal is filler-specific
rendering, which ordinary probes learn and which does not occur in sentences. For commercial TTS that share is
larger still, and the shared part is weaker.

\section{Confounds}
\label{sec:confounds}
\textbf{Edges at controlled length.} Trimming 80\,ms from both ends removes synthesis onset and offset but also
shortens a clip by about a quarter. We separate the two with sentence crops, which have no edges. Crops
duration-matched to \cond{A} and to \cond{At} give the pure length effect over the same range, and the edge effect
is the difference-in-differences, with all cells cut to equal clip counts (Table~\ref{tab:edge}). In Arm 1 the edge
effect is clear (WavLM-L: $-6.2$ EER points, $-5.6$ accuracy points; LFCC: $-10.0$ and $-12.8$), while length alone
changes nothing over this range. In Arms 2 and 3 we find no significant edge effect beyond length, but the intervals are wide
(half-widths of 7--15 points in Arm 3 and 10--23 in Arm 2) and exclude neither outcome; the Arm 3 detection
estimates for WavLM-L and XLS-R lean towards an edge effect ($-6.8$ and $-5.7$). Edge artefacts are therefore established for isolated vocoded
clips, not for isolated TTS output.

\begin{table*}[t]
\centering
\caption{Edge effect at controlled length, in-condition (points, sign-adjusted; $<0$: trimming hurts). At$-$A:
naive trimming effect. Length only: crops matched to At minus crops matched to A. Edge (DiD): the difference. 5
repetitions; 95\% CIs.}
\label{tab:edge}
\footnotesize
\begin{tabular}{@{}llllllll@{}}
\toprule
 & & \multicolumn{3}{c}{Detection (EER, pts)} & \multicolumn{3}{c}{Attribution (pts)} \\
\cmidrule(lr){3-5}\cmidrule(lr){6-8}
Arm & Feature & \cond{At}$-$\cond{A} & length only & edge (DiD) & \cond{At}$-$\cond{A} & length only & edge (DiD) \\
\midrule
Arm 1 & LFCC & $-$10.3 \scriptsize[$-$13, $-$8] & $-$0.3 \scriptsize[$-$4, 3] & $-$10.0 \scriptsize[$-$15, $-$5] & $-$12.5 \scriptsize[$-$15, $-$10] & +0.3 \scriptsize[$-$2, 3] & $-$12.8 \scriptsize[$-$17, $-$9] \\
 & WavLM-L & $-$6.2 \scriptsize[$-$8, $-$4] & +0.0 \scriptsize[$-$3, 3] & $-$6.2 \scriptsize[$-$10, $-$1] & $-$7.2 \scriptsize[$-$10, $-$5] & $-$1.6 \scriptsize[$-$4, 1] & $-$5.6 \scriptsize[$-$9, $-$2] \\
 & XLS-R & $-$5.3 \scriptsize[$-$8, $-$3] & $-$0.9 \scriptsize[$-$4, 2] & $-$4.5 \scriptsize[$-$9, 0] & $-$3.5 \scriptsize[$-$5, $-$2] & $-$0.3 \scriptsize[$-$2, 2] & $-$3.3 \scriptsize[$-$6, 0] \\
\addlinespace
Arm 2 & LFCC & +2.5 \scriptsize[$-$10, 16] & +3.4 \scriptsize[$-$9, 15] & $-$0.8 \scriptsize[$-$15, 16] & $-$8.0 \scriptsize[$-$18, 2] & $-$4.3 \scriptsize[$-$21, 12] & $-$3.7 \scriptsize[$-$25, 20] \\
 & WavLM-L & $-$2.8 \scriptsize[$-$11, 7] & $-$3.0 \scriptsize[$-$18, 11] & +0.1 \scriptsize[$-$16, 16] & $-$3.8 \scriptsize[$-$13, 5] & $-$1.7 \scriptsize[$-$12, 11] & $-$2.1 \scriptsize[$-$15, 10] \\
 & XLS-R & $-$8.1 \scriptsize[$-$16, $-$1] & $-$3.5 \scriptsize[$-$20, 14] & $-$4.7 \scriptsize[$-$24, 14] & $-$1.8 \scriptsize[$-$9, 7] & +1.7 \scriptsize[$-$7, 11] & $-$3.4 \scriptsize[$-$14, 6] \\
\addlinespace
Arm 3 & LFCC & $-$0.8 \scriptsize[$-$7, 5] & +0.1 \scriptsize[$-$8, 7] & $-$0.9 \scriptsize[$-$8, 8] & $-$1.5 \scriptsize[$-$11, 7] & $-$5.2 \scriptsize[$-$16, 4] & +3.6 \scriptsize[$-$11, 20] \\
 & WavLM-L & $-$5.5 \scriptsize[$-$11, $-$1] & +1.4 \scriptsize[$-$5, 9] & $-$6.8 \scriptsize[$-$16, 1] & $-$2.9 \scriptsize[$-$8, 2] & $-$4.6 \scriptsize[$-$11, 2] & +1.7 \scriptsize[$-$7, 10] \\
 & XLS-R & $-$7.6 \scriptsize[$-$14, $-$2] & $-$1.9 \scriptsize[$-$7, 3] & $-$5.7 \scriptsize[$-$12, 1] & $-$6.0 \scriptsize[$-$12, $-$1] & $-$6.1 \scriptsize[$-$16, 3] & +0.2 \scriptsize[$-$11, 10] \\
\bottomrule
\end{tabular}

\end{table*}

\textbf{Length.} Long test sets are easy whatever the training condition. In Arm 1, concatenated trimmed fillers
are 7--17 points easier to attribute than single trimmed fillers, and concatenated sentence crops show a smaller but
gain (6--10 points; LFCC +2, not significant). Once length and edges are controlled, filler content changes attribution by at most about 2 points, except for
LFCC (+10 to +13) (Appendix~\ref{app:length}; Arm 1, original training sets, test-only CIs). Off-the-shelf AntiDeepfake detectors~\cite{ge2025antideepfake} behave the same way: their
EER in Arms 1--2 is 5--12\% on sentences but 21--49\% on fillers, words and crops; in Arm 3 it is 14--25\% on sentences, 41--52\% on fillers and 35--56\% on words and crops. For
these detectors shortness, not filler content, is the difficulty.

\textbf{Recording channel and speaker.} In the TTS arms the real clip is headset audio and the fake is a rendering,
so detection could exploit channel or voice differences. A channel-only baseline (noise-floor and spectral-colouring
descriptors) reaches 14--34\% EER in Arm 2 and 11--18\% in Arm 3 (untrimmed conditions), far worse than the learned SSL features (about 2--10\% EER on average over conditions). A
speaker-only baseline (ECAPA-TDNN~\cite{desplanques2020ecapa}, SpeechBrain~\cite{ravanelli2021speechbrain}) reaches 16--29\% and 8--20\%. Masking the noise floor
with added pink noise, and removing between-speaker directions, leave the H2 conclusions unchanged. These controls
have limited power. Hand-crafted descriptors bound only what a \emph{simple} channel cue achieves. Added noise also
masks low-level synthesis artefacts. Speaker removal leaves the within-speaker drift between a clone and its real
twin, which is itself a generator property. These controls find no evidence of a channel or speaker shortcut; they do not rule
one out.

\section{Limitations}
\label{sec:limits}
\textbf{Scope.} Closed-set attribution among four or five systems per family; English meeting speech; one commercial
vendor. Open-set attribution, unseen generators and other languages are untested. Fillers were synthesised in
isolation. Fillers cut from inside longer generated utterances, which have neither edges nor isolated rendering,
are the natural next test.

\textbf{Small sets and unstable cells.} The open-TTS arm has small strict sets (90 filler training clips per fold;
41 trimmed fillers in total; filler strings from only 9 speakers, so about 6 per fold once matched). Some of its trimmed-filler cells select the probe layer on inner folds of two to three
clips. An equally valid tie-break between equally scored layers moved such cells by up to 12 points, and changed two
unmatched Arm-3 detection cells of Table~\ref{tab:h2} (XLS-R $-0.8$ vs.\ $-10.3$; ADF-MMS $+2.7$ vs.\ $-1.9$); their matched verdicts do not change. We do not base any conclusion on individual cells of that kind;
the conclusions rest on patterns across cells.

\textbf{Statistics.} The training-aware CIs retrain on 20 draws of 80\% of the speakers, not on bootstrap resamples, and
the probe layer chosen on each fold's full training data is reused across repetitions. The $\pm5$-point margin is a convention applied
to accuracy and EER alike. No correction for multiple comparisons is applied; conclusions rest on patterns across cells. The MLP keeps the architecture and regularisation
chosen by the original tuning on the full training sets and re-selects only the number of epochs on each matched
draw; its original cells reproduce to within 1 point on average (at most 4.5), the run-to-run variability of MLP
training on different hardware. The MLP was not run on ADF-MMS, which the original non-linear tuning did not include; tuning it is left to the next version.

\textbf{Oracle analyses.} $\Delta$E, the content-removed offsets and the sentence-subspace projection need
information an attributor does not have (a real twin, all generator versions, labelled sentences). They explain the
transfer failure; only real-reference normalisation is deployable.

\section{Conclusion and Recommendations}
Fillers carry a speech generator's fingerprint, but they are poor material from which to learn one for ordinary
speech. For vocoders the main obstacle is a condition-wide shift, and normalising against genuine recordings of each
material type removes it for four of the five main features. For text-to-speech systems the generator renders fillers differently from words, and much
of what a probe learns from fillers is that rendering. For practice:
\begin{itemize}
\item Train attributors on material rendered in the same context as the target: crops of running speech transfer
best, isolated short synthesis worst.
\item Normalise each material type against genuine recordings of the same type, which also repairs fixed-threshold
detection across conditions.
\item Control short-clip studies for edges (trimmed clips, interior crops) and for length; avoid concatenating
separately synthesised segments, or trim each segment before concatenating.
\item Read early SSL layers. The shared trace is strongest at the CNN output, and for WavLM-L last-layer read-outs lose most of it.
\item Report training-aware uncertainty and equivalence margins. Test-only intervals overstate certainty, most for
detection.
\end{itemize}

\textbf{Ethics.} Real speech is from AMI (CC BY 4.0), whose participants consented to recording and research
distribution. All synthetic speech, including the Arm 3 clones of AMI speakers, was generated only to study detection
and attribution; no one was impersonated or contacted; cloned audio is not released.

\bibliographystyle{IEEEtran}
\bibliography{references,preprint_extra}

\appendices
\section{Reproducibility}
\label{app:repro}
Ridge results on frozen features are deterministic given the folds; MLP results vary slightly between runs
(Sec.~\ref{sec:limits}). The contrasts were computed by two
independent implementations of the same protocol; their unmatched cells agree exactly (to two decimals) in Arms 1
and 3 and to within 0.23 points in Arm 2. For the filler strings (Arm 1--2 features re-extracted from audio), the unmatched cells agree
with the original analysis to within 0.02 points in Arms 1 and 3 and 0.33 in Arm 2. Code and a
reproduction notebook are available from the authors: \texttt{sanjith.kumar@detectif.ai}.

\section{Commercial TTS with Stock Voices}
\label{app:stock}
The same four ElevenLabs models rendered the AMI texts in the 50 premade voices. The real class is therefore a
different speaker and channel, and only attribution is interpretable. Its audio was not retained, so this arm could
not be rerun with matched training sets. Its intervals are test-only and should be read as narrower than they would
be with training variance. The pattern is broadly that of Arm 3. Fillers are more model-specific than words in-condition (+9 to
+17 points). Filler-trained attributors are near chance on sentences (25--33\%, chance 25\%) although they reach
78--93\% on fillers, so H2 is worse beyond the margin for 4 of the 5 main features (for XLS-R, word training is near chance on
sentences too, so the two are equivalent). The spectral analyses do not apply without a
matched real twin.

\section{Further Features}
\label{app:more}
A residual spectrum ($x-\mathrm{wiener}(x)$, after~\cite{pizarro2024residual}), AASIST~\cite{jung2022aasist} and two
further AntiDeepfake encoders (wav2vec~2.0-Large~\cite{baevski2020wav2vec2}, HuBERT-XL~\cite{hsu2021hubert}) give the same H2 picture. Matched H2 attribution for the residual is $-6.9$,
$-24.2$ and $-40.5$ points in Arms 1--3; the two encoders were evaluated with unmatched sets only (H2 $-10.5$ to
$-26.2$ points). AASIST, used off the shelf, transfers to sentences at chance from fillers and words alike (20--28\%), so H2 is uninformative there.

\section{Filler Strings}
\label{app:long}
\textbf{Question.} Could fillers become useful training material if they were as long as sentences? Each string
(\cond{E}) concatenates one speaker's separately synthesised fillers to a target length of 3--6\,s; \cond{Et} trims every segment by
80\,ms at both ends before concatenation, which removes the internal synthesis edges. We compare strings with sentences
(\cond{C}) within their own condition (H3: \tr{E}{E} vs.\ \tr{C}{C}; H3t with \cond{Et}) and as training material for
sentences (H3b: \tr{E}{C} vs.\ \tr{C}{C}; H3bt with \cond{Et}).

\textbf{Matching matters even more here.} Strings come only from the E-side half of each fold's speakers (the
reverse of single fillers), and a few speakers with many fillers supply most strings. In the original training sets
strings therefore had far fewer speakers than sentences: 41 vs.\ 92 per fold in Arm 1, 20 vs.\ 82 in Arm 3, and 7
vs.\ 76 in Arm 2. As for the main contrasts, we match both sides on training speakers and clips (20 repetitions,
training-aware CIs). In Arm 2 the matched sets are very small (about 6 speakers and 19 clips per fold for \cond{E}, 4 and 12 for \cond{Et}).

\textbf{Results} (Tables~\ref{tab:stringsatt} and~\ref{tab:stringsdet}).
\emph{As training material for sentences, strings are clearly worse} than sentences: by 6--33 points in Arm 1,
21--38 in Arm 2 and 41--59 in Arm 3 (attribution, LFCC, TRILLsson and SSL features), beyond the 5-point margin in 27 of
30 such cells and significantly worse, without the margin being excluded, in the other three. Detection agrees (beyond the margin in 13 of 15 H3b cells).
\emph{Within their own condition, strings are about as informative as sentences}: equivalent or better for every
feature in Arm 1, equivalent, non-inferior or better for four of the five main features in Arm 3 (WavLM-L inconclusive), and mostly
inconclusive in Arm 2 (TRILLsson better); the residual feature is inconclusive in Arm 3 and worse in Arm 2. With the
unmatched strict-split training sets, sentences look better in-condition in Arm 2 (e.g.\ LFCC $-15.0$
points). That comes from the speaker imbalance: keeping the imbalance but including training variance leaves it
($-15.1$); matching removes it ($+2.2$).
\emph{Trimming before concatenation} removes the strings' in-condition advantage in Arm 1 (two features better with
\cond{E}, none with \cond{Et}), consistent with the edge effect of Sec.~\ref{sec:confounds}: concatenating separately
synthesised segments multiplies isolated-synthesis edges, which probes then exploit. Studies should avoid
concatenating separately synthesised segments, or trim each segment before concatenating.

\begin{table*}[!t]
\centering
\caption{Filler strings, attribution: matched contrasts (points; $>0$ favours the strings). H3: \tr{E}{E} vs.\
\tr{C}{C}; H3b: \tr{E}{C} vs.\ \tr{C}{C}; H3t, H3bt: the same with \cond{Et}. Verdicts as in Table~\ref{tab:h2}.}
\label{tab:stringsatt}
\scriptsize
\begin{tabular}{@{}lllclclclc@{}}
\toprule
 & & \multicolumn{2}{c}{H3} & \multicolumn{2}{c}{H3b} & \multicolumn{2}{c}{H3t} & \multicolumn{2}{c}{H3bt} \\
\cmidrule(lr){3-4}\cmidrule(lr){5-6}\cmidrule(lr){7-8}\cmidrule(lr){9-10}
Arm & Feature & $\Delta$ [95\% CI] & $\pm$5 & $\Delta$ [95\% CI] & $\pm$5 & $\Delta$ [95\% CI] & $\pm$5 & $\Delta$ [95\% CI] & $\pm$5 \\
\midrule
Arm 1 & LFCC & +4.1 \scriptsize[$-$1, 8] & B & $-$25.0 \scriptsize[$-$29, $-$22] & W$_{>}$ & $-$3.4 \scriptsize[$-$9, 2] & ? & $-$33.2 \scriptsize[$-$40, $-$26] & W$_{>}$ \\
 & Residual & $-$1.4 \scriptsize[$-$4, 1] & E & $-$10.5 \scriptsize[$-$13, $-$8] & W$_{>}$ & $-$3.3 \scriptsize[$-$8, 1] & ? & $-$11.4 \scriptsize[$-$14, $-$8] & W$_{>}$ \\
 & TRILLsson & +9.8 \scriptsize[6, 14] & B & $-$23.4 \scriptsize[$-$27, $-$20] & W$_{>}$ & +3.3 \scriptsize[$-$3, 8] & NI & $-$22.1 \scriptsize[$-$27, $-$17] & W$_{>}$ \\
 & WavLM-L & $-$0.6 \scriptsize[$-$2, 0] & E & $-$14.5 \scriptsize[$-$19, $-$9] & W$_{>}$ & $-$3.7 \scriptsize[$-$8, 0] & W$_{<}$ & $-$8.6 \scriptsize[$-$13, $-$3] & W$_{<}$ \\
 & XLS-R & $-$1.6 \scriptsize[$-$4, 0] & E & $-$8.0 \scriptsize[$-$12, $-$5] & W$_{>}$ & $-$0.8 \scriptsize[$-$3, 3] & E & $-$6.9 \scriptsize[$-$13, $-$2] & W$_{<}$ \\
 & ADF-MMS & $-$0.1 \scriptsize[$-$1, 1] & E & $-$5.7 \scriptsize[$-$8, $-$3] & W$_{<}$ & $-$3.7 \scriptsize[$-$10, 0] & W$_{<}$ & $-$12.7 \scriptsize[$-$19, $-$7] & W$_{>}$ \\
\addlinespace
Arm 2 & LFCC & +2.2 \scriptsize[$-$18, 15] & ? & $-$33.6 \scriptsize[$-$40, $-$27] & W$_{>}$ & $-$2.1 \scriptsize[$-$22, 15] & ? & $-$36.4 \scriptsize[$-$44, $-$26] & W$_{>}$ \\
 & Residual & $-$19.7 \scriptsize[$-$43, $-$5] & W$_{>}$ & $-$28.9 \scriptsize[$-$36, $-$20] & W$_{>}$ & $-$15.3 \scriptsize[$-$42, 8] & ? & $-$25.7 \scriptsize[$-$35, $-$14] & W$_{>}$ \\
 & TRILLsson & +18.0 \scriptsize[5, 29] & B & $-$30.7 \scriptsize[$-$39, $-$23] & W$_{>}$ & +14.0 \scriptsize[$-$3, 29] & NI & $-$27.1 \scriptsize[$-$34, $-$21] & W$_{>}$ \\
 & WavLM-L & $-$0.3 \scriptsize[$-$21, 12] & ? & $-$35.2 \scriptsize[$-$46, $-$24] & W$_{>}$ & $-$3.5 \scriptsize[$-$34, 16] & ? & $-$31.3 \scriptsize[$-$41, $-$22] & W$_{>}$ \\
 & XLS-R & +4.3 \scriptsize[$-$12, 13] & ? & $-$21.5 \scriptsize[$-$33, $-$10] & W$_{>}$ & +4.8 \scriptsize[$-$18, 16] & ? & $-$29.9 \scriptsize[$-$40, $-$20] & W$_{>}$ \\
 & ADF-MMS & $-$2.8 \scriptsize[$-$17, 6] & ? & $-$33.9 \scriptsize[$-$44, $-$25] & W$_{>}$ & $-$2.9 \scriptsize[$-$30, 12] & ? & $-$37.6 \scriptsize[$-$46, $-$30] & W$_{>}$ \\
\addlinespace
Arm 3 & LFCC & +3.6 \scriptsize[$-$6, 12] & NI & $-$42.6 \scriptsize[$-$51, $-$36] & W$_{>}$ & +4.9 \scriptsize[$-$2, 12] & NI & $-$41.5 \scriptsize[$-$47, $-$36] & W$_{>}$ \\
 & Residual & $-$7.2 \scriptsize[$-$17, 3] & ? & $-$35.8 \scriptsize[$-$42, $-$29] & W$_{>}$ & $-$9.2 \scriptsize[$-$21, 2] & W$_{<}$ & $-$39.3 \scriptsize[$-$46, $-$34] & W$_{>}$ \\
 & TRILLsson & +12.4 \scriptsize[7, 17] & B & $-$54.3 \scriptsize[$-$60, $-$48] & W$_{>}$ & +11.1 \scriptsize[4, 17] & B & $-$51.7 \scriptsize[$-$59, $-$45] & W$_{>}$ \\
 & WavLM-L & $-$0.5 \scriptsize[$-$7, 5] & ? & $-$55.2 \scriptsize[$-$65, $-$45] & W$_{>}$ & +0.9 \scriptsize[$-$5, 5] & E & $-$53.8 \scriptsize[$-$63, $-$47] & W$_{>}$ \\
 & XLS-R & +0.4 \scriptsize[$-$4, 4] & E & $-$56.4 \scriptsize[$-$65, $-$49] & W$_{>}$ & +1.6 \scriptsize[$-$2, 4] & E & $-$56.1 \scriptsize[$-$63, $-$47] & W$_{>}$ \\
 & ADF-MMS & +3.9 \scriptsize[0, 7] & B & $-$58.7 \scriptsize[$-$67, $-$50] & W$_{>}$ & +2.6 \scriptsize[$-$2, 7] & NI & $-$57.5 \scriptsize[$-$64, $-$49] & W$_{>}$ \\
\bottomrule
\end{tabular}

\end{table*}

\begin{table*}[!t]
\centering
\caption{Filler strings, detection: matched contrasts (EER points, sign-adjusted so that $>0$ favours the strings).}
\label{tab:stringsdet}
\scriptsize
\begin{tabular}{@{}lllclclclc@{}}
\toprule
 & & \multicolumn{2}{c}{H3} & \multicolumn{2}{c}{H3b} & \multicolumn{2}{c}{H3t} & \multicolumn{2}{c}{H3bt} \\
\cmidrule(lr){3-4}\cmidrule(lr){5-6}\cmidrule(lr){7-8}\cmidrule(lr){9-10}
Arm & Feature & $\Delta$ [95\% CI] & $\pm$5 & $\Delta$ [95\% CI] & $\pm$5 & $\Delta$ [95\% CI] & $\pm$5 & $\Delta$ [95\% CI] & $\pm$5 \\
\midrule
Arm 1 & LFCC & $-$0.7 \scriptsize[$-$6, 4] & E & $-$8.4 \scriptsize[$-$12, $-$5] & W$_{>}$ & $-$8.4 \scriptsize[$-$14, $-$2] & W$_{<}$ & $-$12.9 \scriptsize[$-$17, $-$9] & W$_{>}$ \\
 & Residual & $-$3.5 \scriptsize[$-$9, 2] & ? & $-$5.5 \scriptsize[$-$9, $-$2] & W$_{<}$ & $-$4.1 \scriptsize[$-$12, 2] & ? & $-$6.6 \scriptsize[$-$10, $-$3] & W$_{<}$ \\
 & TRILLsson & +4.2 \scriptsize[0, 8] & B & $-$7.9 \scriptsize[$-$12, $-$5] & W$_{>}$ & +1.8 \scriptsize[$-$4, 7] & NI & $-$7.5 \scriptsize[$-$11, $-$4] & W$_{<}$ \\
 & WavLM-L & +0.3 \scriptsize[$-$2, 2] & E & $-$10.1 \scriptsize[$-$15, $-$7] & W$_{>}$ & $-$2.9 \scriptsize[$-$8, 3] & ? & $-$7.1 \scriptsize[$-$12, $-$2] & W$_{<}$ \\
 & XLS-R & $-$0.1 \scriptsize[$-$2, 2] & E & $-$8.5 \scriptsize[$-$14, $-$5] & W$_{>}$ & +0.2 \scriptsize[$-$5, 4] & E & $-$5.4 \scriptsize[$-$11, 0] & W$_{<}$ \\
 & ADF-MMS & $-$0.5 \scriptsize[$-$3, 1] & E & $-$11.1 \scriptsize[$-$15, $-$8] & W$_{>}$ & $-$2.5 \scriptsize[$-$8, 3] & ? & $-$6.8 \scriptsize[$-$11, $-$3] & W$_{<}$ \\
\addlinespace
Arm 2 & LFCC & +7.0 \scriptsize[$-$13, 21] & ? & $-$11.3 \scriptsize[$-$19, $-$2] & W$_{<}$ & +6.4 \scriptsize[$-$14, 24] & ? & $-$12.9 \scriptsize[$-$20, $-$5] & W$_{>}$ \\
 & Residual & +8.0 \scriptsize[$-$15, 24] & ? & $-$1.7 \scriptsize[$-$9, 4] & ? & +6.0 \scriptsize[$-$20, 26] & ? & $-$2.0 \scriptsize[$-$9, 8] & ? \\
 & TRILLsson & +6.4 \scriptsize[$-$5, 16] & NI & $-$19.6 \scriptsize[$-$26, $-$13] & W$_{>}$ & +4.1 \scriptsize[$-$18, 18] & ? & $-$19.5 \scriptsize[$-$30, $-$8] & W$_{>}$ \\
 & WavLM-L & $-$2.7 \scriptsize[$-$23, 9] & ? & $-$15.4 \scriptsize[$-$23, $-$9] & W$_{>}$ & $-$14.3 \scriptsize[$-$25, 15] & ? & $-$11.9 \scriptsize[$-$21, $-$3] & W$_{<}$ \\
 & XLS-R & +0.8 \scriptsize[$-$16, 10] & ? & $-$16.8 \scriptsize[$-$25, $-$7] & W$_{>}$ & $-$11.1 \scriptsize[$-$24, 11] & ? & $-$16.4 \scriptsize[$-$26, $-$7] & W$_{>}$ \\
 & ADF-MMS & $-$4.3 \scriptsize[$-$18, 9] & ? & $-$21.6 \scriptsize[$-$30, $-$12] & W$_{>}$ & $-$12.2 \scriptsize[$-$21, 11] & ? & $-$21.0 \scriptsize[$-$30, $-$12] & W$_{>}$ \\
\addlinespace
Arm 3 & LFCC & $-$0.8 \scriptsize[$-$7, 3] & ? & $-$14.7 \scriptsize[$-$21, $-$9] & W$_{>}$ & $-$1.1 \scriptsize[$-$8, 4] & ? & $-$16.8 \scriptsize[$-$26, $-$11] & W$_{>}$ \\
 & Residual & $-$11.3 \scriptsize[$-$21, $-$3] & W$_{<}$ & $-$15.8 \scriptsize[$-$21, $-$11] & W$_{>}$ & $-$7.0 \scriptsize[$-$17, 2] & ? & $-$14.9 \scriptsize[$-$22, $-$8] & W$_{>}$ \\
 & TRILLsson & +3.2 \scriptsize[$-$1, 7] & NI & $-$36.0 \scriptsize[$-$43, $-$28] & W$_{>}$ & +2.7 \scriptsize[$-$2, 7] & NI & $-$28.2 \scriptsize[$-$37, $-$18] & W$_{>}$ \\
 & WavLM-L & +1.1 \scriptsize[$-$4, 5] & E & $-$8.8 \scriptsize[$-$16, $-$3] & W$_{<}$ & $-$0.5 \scriptsize[$-$6, 3] & E & $-$8.6 \scriptsize[$-$15, $-$3] & W$_{<}$ \\
 & XLS-R & +1.7 \scriptsize[$-$1, 4] & E & $-$12.5 \scriptsize[$-$20, $-$6] & W$_{>}$ & +0.3 \scriptsize[$-$3, 3] & E & $-$7.0 \scriptsize[$-$17, $-$2] & W$_{<}$ \\
 & ADF-MMS & +1.6 \scriptsize[0, 4] & E & $-$11.2 \scriptsize[$-$18, $-$6] & W$_{>}$ & +0.7 \scriptsize[$-$3, 4] & E & $-$10.1 \scriptsize[$-$20, $-$4] & W$_{<}$ \\
\bottomrule
\end{tabular}

\end{table*}

\section{Complete Matched Results}
\label{app:tables}
Tables~\ref{tab:appatt} and~\ref{tab:appdet} give every within-condition (H1, H1t) and transfer (H2, H2b, H2t)
contrast for all six features, with matched training sets (equal training speakers and clips, 20 repetitions) and
95\% CIs that include training variance. $\Delta$ is sign-adjusted: positive favours the filler side. H1: \tr{A}{A}
vs.\ \tr{B}{B}; H2: \tr{A}{C} vs.\ \tr{B}{C}; H2b: \tr{A}{C} vs.\ \tr{D}{C}; H1t and H2t: as H1 and H2 with trimmed
clips (\cond{At}, \cond{Bt}). Verdicts as in Table~\ref{tab:h2}.

\begin{table*}[!t]
\centering
\caption{Attribution, complete matched contrasts (points; accuracy). $\Delta$: mean of 20 repetitions with the
95\% CI; verdicts as in Table~\ref{tab:h2}.}
\label{tab:appatt}
\scriptsize
\begin{tabular}{@{}lllclclclclc@{}}
\toprule
 & & \multicolumn{2}{c}{H1} & \multicolumn{2}{c}{H2} & \multicolumn{2}{c}{H2b} & \multicolumn{2}{c}{H1t} & \multicolumn{2}{c}{H2t} \\
\cmidrule(lr){3-4}\cmidrule(lr){5-6}\cmidrule(lr){7-8}\cmidrule(lr){9-10}\cmidrule(lr){11-12}
Arm & Feature & $\Delta$ [95\% CI] & $\pm$5 & $\Delta$ [95\% CI] & $\pm$5 & $\Delta$ [95\% CI] & $\pm$5 & $\Delta$ [95\% CI] & $\pm$5 & $\Delta$ [95\% CI] & $\pm$5 \\
\midrule
Arm 1 & LFCC & +3.9 \scriptsize[0, 8] & B & $-$11.6 \scriptsize[$-$19, $-$5] & W$_{>}$ & $-$12.8 \scriptsize[$-$20, $-$9] & W$_{>}$ & +2.8 \scriptsize[$-$2, 7] & NI & $-$12.7 \scriptsize[$-$20, $-$7] & W$_{>}$ \\
 & Residual & +0.5 \scriptsize[$-$5, 6] & NI & $-$6.9 \scriptsize[$-$10, $-$3] & W$_{<}$ & $-$7.7 \scriptsize[$-$10, $-$5] & W$_{>}$ & +1.2 \scriptsize[$-$4, 7] & NI & $-$6.5 \scriptsize[$-$10, $-$3] & W$_{<}$ \\
 & TRILLsson & +9.6 \scriptsize[6, 13] & B & $-$11.4 \scriptsize[$-$15, $-$8] & W$_{>}$ & $-$18.5 \scriptsize[$-$21, $-$15] & W$_{>}$ & +5.6 \scriptsize[2, 9] & B & $-$11.8 \scriptsize[$-$16, $-$7] & W$_{>}$ \\
 & WavLM-L & +1.6 \scriptsize[$-$2, 5] & E & $-$5.7 \scriptsize[$-$10, 0] & W$_{<}$ & $-$8.7 \scriptsize[$-$12, $-$6] & W$_{>}$ & $-$3.9 \scriptsize[$-$9, 1] & W$_{<}$ & $-$10.3 \scriptsize[$-$15, $-$5] & W$_{>}$ \\
 & XLS-R & +0.8 \scriptsize[$-$3, 4] & E & $-$3.4 \scriptsize[$-$7, 2] & ? & $-$7.2 \scriptsize[$-$10, $-$4] & W$_{<}$ & $-$1.7 \scriptsize[$-$6, 2] & ? & $-$3.8 \scriptsize[$-$9, 2] & ? \\
 & ADF-MMS & $-$0.8 \scriptsize[$-$4, 3] & E & $-$4.9 \scriptsize[$-$11, 0] & W$_{<}$ & $-$4.8 \scriptsize[$-$8, $-$1] & W$_{<}$ & $-$3.1 \scriptsize[$-$9, 2] & ? & $-$2.3 \scriptsize[$-$8, 3] & ? \\
\addlinespace
Arm 2 & LFCC & +0.7 \scriptsize[$-$7, 8] & ? & $-$27.3 \scriptsize[$-$34, $-$19] & W$_{>}$ & $-$24.8 \scriptsize[$-$33, $-$18] & W$_{>}$ & +7.1 \scriptsize[$-$6, 19] & NI & $-$24.9 \scriptsize[$-$34, $-$16] & W$_{>}$ \\
 & Residual & $-$15.0 \scriptsize[$-$25, $-$6] & W$_{>}$ & $-$24.2 \scriptsize[$-$32, $-$15] & W$_{>}$ & $-$25.1 \scriptsize[$-$30, $-$21] & W$_{>}$ & $-$10.2 \scriptsize[$-$21, 3] & ? & $-$27.6 \scriptsize[$-$36, $-$19] & W$_{>}$ \\
 & TRILLsson & +13.2 \scriptsize[5, 21] & B & $-$17.1 \scriptsize[$-$28, $-$10] & W$_{>}$ & $-$20.9 \scriptsize[$-$28, $-$13] & W$_{>}$ & +24.3 \scriptsize[15, 35] & B & $-$15.9 \scriptsize[$-$20, $-$11] & W$_{>}$ \\
 & WavLM-L & +0.9 \scriptsize[$-$5, 6] & NI & $-$12.9 \scriptsize[$-$22, $-$4] & W$_{>}$ & $-$18.6 \scriptsize[$-$26, $-$11] & W$_{>}$ & +2.3 \scriptsize[$-$6, 11] & NI & $-$24.6 \scriptsize[$-$36, $-$13] & W$_{>}$ \\
 & XLS-R & $-$0.3 \scriptsize[$-$6, 5] & E & $-$25.4 \scriptsize[$-$34, $-$18] & W$_{>}$ & $-$22.2 \scriptsize[$-$31, $-$15] & W$_{>}$ & $-$2.9 \scriptsize[$-$12, 7] & ? & $-$32.6 \scriptsize[$-$45, $-$15] & W$_{>}$ \\
 & ADF-MMS & +0.0 \scriptsize[$-$5, 5] & E & $-$16.7 \scriptsize[$-$28, $-$6] & W$_{>}$ & $-$19.5 \scriptsize[$-$27, $-$12] & W$_{>}$ & +1.1 \scriptsize[$-$7, 9] & ? & $-$29.3 \scriptsize[$-$49, $-$11] & W$_{>}$ \\
\addlinespace
Arm 3 & LFCC & +9.8 \scriptsize[4, 15] & B & $-$23.9 \scriptsize[$-$30, $-$15] & W$_{>}$ & $-$30.3 \scriptsize[$-$37, $-$24] & W$_{>}$ & +19.1 \scriptsize[10, 28] & B & $-$16.8 \scriptsize[$-$23, $-$10] & W$_{>}$ \\
 & Residual & +1.0 \scriptsize[$-$6, 8] & NI & $-$40.5 \scriptsize[$-$47, $-$34] & W$_{>}$ & $-$42.7 \scriptsize[$-$49, $-$36] & W$_{>}$ & +1.9 \scriptsize[$-$6, 9] & NI & $-$39.2 \scriptsize[$-$47, $-$32] & W$_{>}$ \\
 & TRILLsson & +13.6 \scriptsize[8, 19] & B & $-$21.6 \scriptsize[$-$29, $-$15] & W$_{>}$ & $-$38.7 \scriptsize[$-$45, $-$33] & W$_{>}$ & +14.4 \scriptsize[6, 22] & B & $-$25.3 \scriptsize[$-$31, $-$18] & W$_{>}$ \\
 & WavLM-L & +5.0 \scriptsize[1, 9] & B & $-$25.0 \scriptsize[$-$34, $-$10] & W$_{>}$ & $-$39.0 \scriptsize[$-$48, $-$30] & W$_{>}$ & +6.3 \scriptsize[0, 12] & B & $-$31.6 \scriptsize[$-$45, $-$20] & W$_{>}$ \\
 & XLS-R & +5.0 \scriptsize[1, 9] & B & $-$15.6 \scriptsize[$-$31, $-$6] & W$_{>}$ & $-$39.7 \scriptsize[$-$48, $-$29] & W$_{>}$ & +5.8 \scriptsize[0, 11] & B & $-$26.0 \scriptsize[$-$40, $-$17] & W$_{>}$ \\
 & ADF-MMS & +4.0 \scriptsize[0, 8] & B & $-$27.1 \scriptsize[$-$41, $-$15] & W$_{>}$ & $-$38.8 \scriptsize[$-$53, $-$24] & W$_{>}$ & +5.6 \scriptsize[$-$1, 12] & B & $-$34.5 \scriptsize[$-$48, $-$23] & W$_{>}$ \\
\bottomrule
\end{tabular}

\end{table*}

\begin{table*}[!t]
\centering
\caption{Detection, complete matched contrasts (points; EER, sign-adjusted so that $>0$ favours fillers).
Conventions as in Table~\ref{tab:appatt}.}
\label{tab:appdet}
\scriptsize
\begin{tabular}{@{}lllclclclclc@{}}
\toprule
 & & \multicolumn{2}{c}{H1} & \multicolumn{2}{c}{H2} & \multicolumn{2}{c}{H2b} & \multicolumn{2}{c}{H1t} & \multicolumn{2}{c}{H2t} \\
\cmidrule(lr){3-4}\cmidrule(lr){5-6}\cmidrule(lr){7-8}\cmidrule(lr){9-10}\cmidrule(lr){11-12}
Arm & Feature & $\Delta$ [95\% CI] & $\pm$5 & $\Delta$ [95\% CI] & $\pm$5 & $\Delta$ [95\% CI] & $\pm$5 & $\Delta$ [95\% CI] & $\pm$5 & $\Delta$ [95\% CI] & $\pm$5 \\
\midrule
Arm 1 & LFCC & +1.2 \scriptsize[$-$3, 5] & E & $-$4.3 \scriptsize[$-$7, $-$1] & W$_{<}$ & $-$0.5 \scriptsize[$-$3, 2] & E & +0.1 \scriptsize[$-$4, 5] & E & $-$2.8 \scriptsize[$-$6, 1] & ? \\
 & Residual & $-$1.8 \scriptsize[$-$7, 3] & ? & $-$2.4 \scriptsize[$-$6, 0] & W$_{<}$ & $-$1.3 \scriptsize[$-$4, 2] & E & $-$0.5 \scriptsize[$-$5, 4] & E & $-$1.3 \scriptsize[$-$5, 3] & E \\
 & TRILLsson & +2.3 \scriptsize[$-$2, 6] & NI & $-$3.1 \scriptsize[$-$6, $-$1] & W$_{<}$ & $-$6.4 \scriptsize[$-$9, $-$4] & W$_{<}$ & +1.5 \scriptsize[$-$1, 4] & E & $-$3.2 \scriptsize[$-$7, 1] & ? \\
 & WavLM-L & $-$0.4 \scriptsize[$-$5, 4] & E & $-$4.1 \scriptsize[$-$12, 2] & ? & $-$5.2 \scriptsize[$-$9, $-$2] & W$_{<}$ & $-$2.3 \scriptsize[$-$7, 2] & ? & $-$7.2 \scriptsize[$-$17, 1] & W$_{<}$ \\
 & XLS-R & +0.6 \scriptsize[$-$3, 4] & E & $-$2.3 \scriptsize[$-$9, 2] & ? & $-$6.3 \scriptsize[$-$10, $-$3] & W$_{<}$ & $-$1.4 \scriptsize[$-$6, 3] & E & $-$5.6 \scriptsize[$-$15, 0] & W$_{<}$ \\
 & ADF-MMS & $-$0.9 \scriptsize[$-$6, 4] & E & $-$5.3 \scriptsize[$-$14, 3] & ? & $-$7.6 \scriptsize[$-$17, $-$2] & W$_{<}$ & $-$1.7 \scriptsize[$-$6, 4] & ? & $-$7.8 \scriptsize[$-$20, 2] & ? \\
\addlinespace
Arm 2 & LFCC & $-$1.3 \scriptsize[$-$10, 8] & ? & $-$9.3 \scriptsize[$-$14, $-$4] & W$_{<}$ & $-$7.4 \scriptsize[$-$12, $-$2] & W$_{<}$ & +7.1 \scriptsize[$-$11, 20] & ? & $-$13.7 \scriptsize[$-$23, $-$4] & W$_{>}$ \\
 & Residual & +0.3 \scriptsize[$-$11, 10] & ? & $-$6.8 \scriptsize[$-$13, $-$1] & W$_{<}$ & $-$8.0 \scriptsize[$-$14, $-$2] & W$_{<}$ & +7.2 \scriptsize[$-$6, 21] & NI & $-$2.7 \scriptsize[$-$9, 3] & ? \\
 & TRILLsson & +0.5 \scriptsize[$-$8, 9] & ? & $-$15.9 \scriptsize[$-$24, $-$9] & W$_{>}$ & $-$22.2 \scriptsize[$-$29, $-$15] & W$_{>}$ & +7.9 \scriptsize[$-$4, 19] & NI & $-$16.0 \scriptsize[$-$23, $-$9] & W$_{>}$ \\
 & WavLM-L & $-$2.5 \scriptsize[$-$8, 3] & ? & $-$15.3 \scriptsize[$-$23, $-$8] & W$_{>}$ & $-$18.2 \scriptsize[$-$27, $-$9] & W$_{>}$ & +3.0 \scriptsize[$-$8, 13] & ? & $-$9.8 \scriptsize[$-$23, 2] & ? \\
 & XLS-R & +0.2 \scriptsize[$-$5, 6] & NI & $-$12.0 \scriptsize[$-$22, $-$2] & W$_{<}$ & $-$19.8 \scriptsize[$-$31, $-$10] & W$_{>}$ & +1.2 \scriptsize[$-$9, 11] & ? & $-$15.5 \scriptsize[$-$26, $-$6] & W$_{>}$ \\
 & ADF-MMS & +1.6 \scriptsize[$-$4, 7] & NI & $-$7.4 \scriptsize[$-$19, 3] & ? & $-$13.0 \scriptsize[$-$25, $-$1] & W$_{<}$ & $-$1.0 \scriptsize[$-$11, 10] & ? & $-$17.0 \scriptsize[$-$27, $-$7] & W$_{>}$ \\
\addlinespace
Arm 3 & LFCC & +0.1 \scriptsize[$-$4, 4] & E & $-$14.2 \scriptsize[$-$27, $-$8] & W$_{>}$ & $-$12.9 \scriptsize[$-$22, $-$7] & W$_{>}$ & $-$1.1 \scriptsize[$-$6, 4] & ? & $-$11.1 \scriptsize[$-$18, $-$5] & W$_{>}$ \\
 & Residual & $-$4.9 \scriptsize[$-$11, 2] & ? & $-$10.7 \scriptsize[$-$17, $-$5] & W$_{>}$ & $-$10.9 \scriptsize[$-$15, $-$6] & W$_{>}$ & $-$6.3 \scriptsize[$-$14, 3] & ? & $-$9.5 \scriptsize[$-$16, $-$3] & W$_{<}$ \\
 & TRILLsson & $-$0.2 \scriptsize[$-$6, 5] & E & $-$18.1 \scriptsize[$-$26, $-$10] & W$_{>}$ & $-$21.8 \scriptsize[$-$27, $-$15] & W$_{>}$ & $-$0.9 \scriptsize[$-$8, 6] & ? & $-$15.1 \scriptsize[$-$24, $-$8] & W$_{>}$ \\
 & WavLM-L & $-$0.3 \scriptsize[$-$3, 3] & E & $-$6.9 \scriptsize[$-$17, 6] & ? & $-$10.6 \scriptsize[$-$23, $-$4] & W$_{<}$ & $-$3.9 \scriptsize[$-$9, 1] & ? & $-$23.4 \scriptsize[$-$33, $-$8] & W$_{>}$ \\
 & XLS-R & +0.0 \scriptsize[$-$3, 3] & E & $-$2.7 \scriptsize[$-$19, 9] & ? & $-$7.3 \scriptsize[$-$16, $-$2] & W$_{<}$ & $-$1.5 \scriptsize[$-$7, 3] & ? & $-$7.0 \scriptsize[$-$21, 4] & ? \\
 & ADF-MMS & $-$0.1 \scriptsize[$-$3, 3] & E & $-$5.8 \scriptsize[$-$17, 3] & ? & $-$5.4 \scriptsize[$-$20, 19] & ? & $-$1.7 \scriptsize[$-$7, 3] & ? & $-$11.9 \scriptsize[$-$29, 18] & ? \\
\bottomrule
\end{tabular}

\end{table*}

\section{Long-Clip Controls (Arm 1)}
\label{app:length}
Test-only variants built from the Arm 1 filler strings separate length, edges and content (original training sets,
test-only 95\% CIs; probes trained on each of the original conditions A, At, B, Bt, C, D and E, results averaged over these
training conditions; $>0$: the first test set is easier). All variants are test sets only, built from the same
E-side speakers. \cond{E2}: like \cond{E}, but concatenating only long fillers (at least 0.41\,s), so that segments
are long enough to trim; \cond{E2t}: the same segments, each trimmed by 80\,ms; \cond{EBt}: concatenated trimmed
content words; \cond{ED}: concatenated interior sentence crops with \cond{E2}'s segment count and durations
(Table~\ref{tab:length}).

\begin{table*}[!t]
\centering
\caption{Long-clip controls, Arm 1 (points; accuracy, or EER sign-adjusted so that $>0$ means the first test set is
easier).}
\label{tab:length}
\scriptsize
\begin{tabular}{@{}lllllll@{}}
\toprule
 & & \cond{E2t} vs.\ \cond{At} & \cond{ED} vs.\ \cond{D} & \cond{E2} vs.\ \cond{E2t} & \cond{E2t} vs.\ \cond{EBt} & \cond{E2t} vs.\ \cond{ED} \\
Task & Feature & length & length (crops) & edges & filler vs.\ word & filler vs.\ crop \\
\midrule
Attribution & LFCC & +10.6 \scriptsize[5, 16] & +2.4 \scriptsize[$-$5, 7] & +3.6 \scriptsize[3, 5] & +10.0 \scriptsize[6, 15] & +12.8 \scriptsize[9, 17] \\
 & TRILLsson & +6.8 \scriptsize[5, 9] & +7.6 \scriptsize[6, 9] & +3.9 \scriptsize[3, 5] & +0.8 \scriptsize[$-$2, 5] & +0.1 \scriptsize[$-$2, 3] \\
 & WavLM-L & +17.0 \scriptsize[13, 20] & +9.4 \scriptsize[7, 11] & +0.4 \scriptsize[0, 1] & +1.3 \scriptsize[$-$1, 3] & +1.7 \scriptsize[0, 3] \\
 & XLS-R & +11.2 \scriptsize[8, 14] & +6.0 \scriptsize[4, 8] & $-$0.3 \scriptsize[$-$1, 1] & +2.2 \scriptsize[0, 5] & +2.2 \scriptsize[0, 5] \\
 & ADF-MMS & +14.5 \scriptsize[10, 18] & +9.6 \scriptsize[8, 11] & +1.0 \scriptsize[0, 2] & +0.4 \scriptsize[$-$3, 3] & $-$0.9 \scriptsize[$-$3, 1] \\
\addlinespace
Detection & LFCC & +2.4 \scriptsize[$-$3, 8] & +0.2 \scriptsize[$-$6, 7] & +2.1 \scriptsize[1, 3] & $-$0.6 \scriptsize[$-$7, 8] & +3.9 \scriptsize[$-$1, 11] \\
 & TRILLsson & +4.3 \scriptsize[2, 7] & +4.7 \scriptsize[3, 6] & +2.0 \scriptsize[1, 3] & $-$0.5 \scriptsize[$-$6, 3] & $-$0.2 \scriptsize[$-$3, 3] \\
 & WavLM-L & +11.1 \scriptsize[8, 15] & +5.7 \scriptsize[4, 8] & +2.5 \scriptsize[1, 3] & +0.5 \scriptsize[$-$3, 3] & $-$0.3 \scriptsize[$-$2, 2] \\
 & XLS-R & +9.8 \scriptsize[8, 13] & +5.9 \scriptsize[4, 9] & +1.9 \scriptsize[1, 3] & +1.9 \scriptsize[$-$1, 6] & +0.7 \scriptsize[$-$2, 3] \\
 & ADF-MMS & +11.3 \scriptsize[8, 15] & +7.9 \scriptsize[6, 11] & +1.9 \scriptsize[1, 3] & $-$0.9 \scriptsize[$-$4, 3] & $-$0.5 \scriptsize[$-$3, 2] \\
\bottomrule
\end{tabular}
\vspace{-3pt}
\end{table*}

\section{Generator-Subspace Shares}
\label{app:geom}
Share (\%) of each condition's between-generator offset energy inside the sentence generator subspace at the CNN
output (layer 0), folds crossed, given as fillers/words/crops/ceiling (sentences against sentences). Arm 1: WavLM-L 82/89/94/97, XLS-R 79/84/92/96, ADF-MMS 74/80/90/96; Arm 2: WavLM-L 49/72/88/96, XLS-R 46/64/86/96, ADF-MMS 39/59/83/95; Arm 3: WavLM-L 34/54/86/89, XLS-R 28/45/80/90, ADF-MMS 26/39/76/89.

\begin{table*}[!t]
\centering
\caption{MLP probe, attribution: matched contrasts (points; 10 repetitions, 95\% CI; verdicts as in
Table~\ref{tab:h2}).}
\label{tab:mlpatt}
\scriptsize
\begin{tabular}{@{}lllclclclc@{}}
\toprule
 & & \multicolumn{2}{c}{H1} & \multicolumn{2}{c}{H2} & \multicolumn{2}{c}{H2b} & \multicolumn{2}{c}{H2t} \\
\cmidrule(lr){3-4}\cmidrule(lr){5-6}\cmidrule(lr){7-8}\cmidrule(lr){9-10}
Arm & Feature & $\Delta$ [95\% CI] & $\pm$5 & $\Delta$ [95\% CI] & $\pm$5 & $\Delta$ [95\% CI] & $\pm$5 & $\Delta$ [95\% CI] & $\pm$5 \\
\midrule
Arm 1 & LFCC & +2.2 \scriptsize[$-$1, 6] & NI & $-$20.9 \scriptsize[$-$25, $-$15] & W$_{>}$ & $-$21.0 \scriptsize[$-$25, $-$15] & W$_{>}$ & $-$15.6 \scriptsize[$-$20, $-$12] & W$_{>}$ \\
 & TRILLsson & +9.7 \scriptsize[6, 13] & B & $-$9.5 \scriptsize[$-$12, $-$6] & W$_{>}$ & $-$17.6 \scriptsize[$-$20, $-$13] & W$_{>}$ & $-$10.0 \scriptsize[$-$14, $-$4] & W$_{<}$ \\
 & WavLM-L & $-$0.3 \scriptsize[$-$3, 3] & E & $-$6.9 \scriptsize[$-$11, $-$3] & W$_{<}$ & $-$9.5 \scriptsize[$-$13, $-$6] & W$_{>}$ & $-$7.8 \scriptsize[$-$12, $-$4] & W$_{<}$ \\
 & XLS-R & $-$0.3 \scriptsize[$-$4, 3] & E & $-$11.0 \scriptsize[$-$16, $-$6] & W$_{>}$ & $-$12.6 \scriptsize[$-$18, $-$9] & W$_{>}$ & $-$14.2 \scriptsize[$-$20, $-$7] & W$_{>}$ \\
\addlinespace
Arm 2 & LFCC & +1.4 \scriptsize[$-$5, 9] & NI & $-$29.3 \scriptsize[$-$38, $-$21] & W$_{>}$ & $-$29.7 \scriptsize[$-$37, $-$23] & W$_{>}$ & $-$29.5 \scriptsize[$-$36, $-$23] & W$_{>}$ \\
 & TRILLsson & +12.9 \scriptsize[7, 19] & B & $-$18.5 \scriptsize[$-$26, $-$12] & W$_{>}$ & $-$22.2 \scriptsize[$-$29, $-$16] & W$_{>}$ & $-$14.0 \scriptsize[$-$18, $-$10] & W$_{>}$ \\
 & WavLM-L & $-$1.9 \scriptsize[$-$7, 4] & ? & $-$28.1 \scriptsize[$-$40, $-$18] & W$_{>}$ & $-$37.1 \scriptsize[$-$45, $-$30] & W$_{>}$ & $-$24.0 \scriptsize[$-$34, $-$15] & W$_{>}$ \\
 & XLS-R & $-$0.3 \scriptsize[$-$6, 6] & ? & $-$20.1 \scriptsize[$-$27, $-$13] & W$_{>}$ & $-$42.0 \scriptsize[$-$48, $-$35] & W$_{>}$ & $-$17.2 \scriptsize[$-$30, 0] & W$_{<}$ \\
\addlinespace
Arm 3 & LFCC & +10.0 \scriptsize[4, 16] & B & $-$29.6 \scriptsize[$-$38, $-$22] & W$_{>}$ & $-$34.4 \scriptsize[$-$41, $-$28] & W$_{>}$ & $-$23.4 \scriptsize[$-$30, $-$16] & W$_{>}$ \\
 & TRILLsson & +14.0 \scriptsize[10, 18] & B & $-$30.8 \scriptsize[$-$36, $-$25] & W$_{>}$ & $-$44.1 \scriptsize[$-$50, $-$38] & W$_{>}$ & $-$29.7 \scriptsize[$-$34, $-$25] & W$_{>}$ \\
 & WavLM-L & +4.3 \scriptsize[1, 8] & B & $-$37.2 \scriptsize[$-$48, $-$27] & W$_{>}$ & $-$54.6 \scriptsize[$-$60, $-$49] & W$_{>}$ & $-$36.1 \scriptsize[$-$44, $-$26] & W$_{>}$ \\
 & XLS-R & +4.9 \scriptsize[1, 9] & B & $-$13.2 \scriptsize[$-$23, $-$4] & W$_{<}$ & $-$45.1 \scriptsize[$-$54, $-$38] & W$_{>}$ & $-$14.2 \scriptsize[$-$23, $-$5] & W$_{>}$ \\
\bottomrule
\end{tabular}

\end{table*}

\begin{table*}[!t]
\centering
\caption{MLP probe, detection: matched contrasts (EER points, sign-adjusted so that $>0$ favours fillers).}
\label{tab:mlpdet}
\scriptsize
\begin{tabular}{@{}lllclclclc@{}}
\toprule
 & & \multicolumn{2}{c}{H1} & \multicolumn{2}{c}{H2} & \multicolumn{2}{c}{H2b} & \multicolumn{2}{c}{H2t} \\
\cmidrule(lr){3-4}\cmidrule(lr){5-6}\cmidrule(lr){7-8}\cmidrule(lr){9-10}
Arm & Feature & $\Delta$ [95\% CI] & $\pm$5 & $\Delta$ [95\% CI] & $\pm$5 & $\Delta$ [95\% CI] & $\pm$5 & $\Delta$ [95\% CI] & $\pm$5 \\
\midrule
Arm 1 & LFCC & +0.6 \scriptsize[$-$3, 5] & E & $-$8.7 \scriptsize[$-$13, $-$4] & W$_{<}$ & $-$3.2 \scriptsize[$-$8, 0] & W$_{<}$ & $-$7.3 \scriptsize[$-$10, $-$4] & W$_{<}$ \\
 & TRILLsson & +2.9 \scriptsize[0, 6] & B & $-$2.6 \scriptsize[$-$5, 0] & E & $-$4.7 \scriptsize[$-$7, $-$1] & W$_{<}$ & $-$2.5 \scriptsize[$-$7, 2] & ? \\
 & WavLM-L & +1.8 \scriptsize[$-$3, 5] & E & $-$0.7 \scriptsize[$-$8, 6] & ? & $-$5.1 \scriptsize[$-$10, 0] & W$_{<}$ & $-$4.7 \scriptsize[$-$14, 2] & ? \\
 & XLS-R & $-$0.4 \scriptsize[$-$5, 4] & E & $-$5.9 \scriptsize[$-$14, 4] & ? & $-$6.8 \scriptsize[$-$19, $-$1] & W$_{<}$ & $-$2.9 \scriptsize[$-$11, 6] & ? \\
\addlinespace
Arm 2 & LFCC & +2.4 \scriptsize[$-$6, 10] & NI & $-$8.4 \scriptsize[$-$15, $-$2] & W$_{<}$ & $-$4.1 \scriptsize[$-$14, 3] & ? & $-$9.1 \scriptsize[$-$17, 0] & W$_{<}$ \\
 & TRILLsson & $-$1.1 \scriptsize[$-$8, 6] & ? & $-$2.0 \scriptsize[$-$16, 9] & ? & $-$8.4 \scriptsize[$-$17, 0] & W$_{<}$ & $-$9.0 \scriptsize[$-$20, 2] & ? \\
 & WavLM-L & $-$3.9 \scriptsize[$-$10, 2] & ? & $-$27.1 \scriptsize[$-$39, $-$12] & W$_{>}$ & $-$29.5 \scriptsize[$-$44, $-$15] & W$_{>}$ & $-$8.6 \scriptsize[$-$23, 6] & ? \\
 & XLS-R & $-$1.0 \scriptsize[$-$11, 7] & ? & $-$17.6 \scriptsize[$-$34, 6] & ? & $-$33.1 \scriptsize[$-$43, $-$21] & W$_{>}$ & $-$5.7 \scriptsize[$-$15, 4] & ? \\
\addlinespace
Arm 3 & LFCC & $-$1.2 \scriptsize[$-$6, 4] & ? & $-$12.5 \scriptsize[$-$22, $-$6] & W$_{>}$ & $-$7.4 \scriptsize[$-$14, $-$2] & W$_{<}$ & $-$14.8 \scriptsize[$-$28, $-$8] & W$_{>}$ \\
 & TRILLsson & $-$1.2 \scriptsize[$-$6, 3] & E & $-$13.7 \scriptsize[$-$23, $-$6] & W$_{>}$ & $-$18.8 \scriptsize[$-$25, $-$12] & W$_{>}$ & $-$18.3 \scriptsize[$-$25, $-$6] & W$_{>}$ \\
 & WavLM-L & $-$0.1 \scriptsize[$-$3, 3] & E & +2.4 \scriptsize[$-$11, 16] & ? & $-$8.2 \scriptsize[$-$18, $-$2] & W$_{<}$ & $-$5.8 \scriptsize[$-$20, 8] & ? \\
 & XLS-R & +0.0 \scriptsize[$-$2, 3] & E & $-$5.2 \scriptsize[$-$21, 3] & ? & $-$1.5 \scriptsize[$-$9, 9] & ? & +2.0 \scriptsize[$-$12, 18] & ? \\
\bottomrule
\end{tabular}

\end{table*}

\section{MLP Probe}
\label{app:mlp}
The MLP (one or two hidden layers of 512 ReLU units, dropout, weight decay, weighted cross-entropy, Adam, three-seed
ensemble) is trained on the first 10 of the 20 matched draws of Appendix~\ref{app:tables}, so ridge and MLP cells are
paired. Layer, depth, dropout and weight decay come from the original tuning on the full training sets (per fold, 300
layer--architecture candidates for SSL features, 12 for LFCC and TRILLsson, chosen on an inner fold); epochs are
re-selected on an inner fold of each draw. Tables~\ref{tab:mlpatt} and~\ref{tab:mlpdet} follow Table~\ref{tab:appatt}.

\end{document}